\documentclass[11pt]{article}
\usepackage[letterpaper,margin=1.08in]{geometry}
\usepackage{amsmath}
\usepackage{amssymb}
\usepackage{amsthm}
\usepackage{mathrsfs}
\usepackage{booktabs}
\usepackage{enumerate}
\usepackage{cite}
\usepackage[svgnames]{xcolor}
\usepackage{hyperref}
\hypersetup{colorlinks=true,allcolors=Navy,breaklinks=true,
  pdftitle={On the Lengths of Binary Linear Insdel Codes Attaining the (Strict) Half-Singleton Bound},
  pdfauthor={Runqing Qiu, Shixin Zhu, Zhonghua Sun, Yang Li}}
\allowdisplaybreaks
\newtheorem{theorem}{Theorem}
\newtheorem{lemma}[theorem]{Lemma}
\newtheorem{corollary}[theorem]{Corollary}
\newtheorem{example}[theorem]{Example}
\newtheorem{remark}{Remark}
\newtheorem{conjecture}{Conjecture}

\begin{document}
\title{On the Lengths of Binary Linear Insdel Codes Attaining the (Strict) Half-Singleton Bound}
\author{Runqing Qiu, Shixin Zhu, Zhonghua Sun, Yang Li\textsuperscript{\textreferencemark}\thanks{Runqing Qiu, Shixin Zhu and Zhonghua Sun are with the School of Mathematics, Hefei University of Technology, Hefei, 230601, China (email: runqingqiumath@163.com, zhushixinmath@hfut.edu.cn, sunzhonghuas@163.com). Yang Li is with the School of Physical and Mathematical Sciences, Nanyang Technological University, 21 Nanyang Link, Singapore 637371, Singapore (email: yanglimath@163.com).}}
\date{}
\maketitle

\begin{abstract}
Let $\mathscr{C}$ be a linear $[n,k]$ code with $n\ge2k$. The half-Singleton bound asserts that the minimum insertion-deletion (insdel for short) distance of $\mathscr{C}$ is at most $2(n-2k+2)$. If $\mathscr{C}$ does not contain the all-one codeword, then the strict half-Singleton bound $2(n-2k+1)$ holds. Ji \emph{et al.}\ (2023) proposed a conjecture on the lengths of binary linear codes attaining these two bounds. In this paper, we prove that every binary linear $[2k+2,k]$ code without the all-one codeword has minimum insdel distance at most $4$ for $k\ge2$. Using this result, we completely solve the conjecture for $k\ge2$. More precisely, for every $k\ge2$, the maximum length of binary linear codes attaining the half-Singleton bound is $2k$, and the maximum length of binary linear codes without the all-one codeword attaining the strict half-Singleton bound is $2k+1$. An example over $\mathbb{F}_4$ shows that the result does not extend to nonbinary codes.
\end{abstract}


\section{Introduction}\label{section001}
Insertions and deletions of symbols shift the positions of all subsequent symbols. Such synchronization errors occur in racetrack memories~\cite{Chee2017}, language processing~\cite{Brill2000} and DNA-based data storage~\cite{Lenz2020}. Codes correcting them, called \emph{insertion-deletion} (\emph{insdel} for short) codes, go back to Varshamov and Tenengolts~\cite{Varshamov1965} and Levenshtein~\cite{Levenshtein1966,Levenshtein1970}, and to Tenengolts~\cite{Tenengolts1984} for nonbinary alphabets. Low-redundancy codes correcting a fixed number of insdel errors were constructed in~\cite{Brakensiek2018,Sima2021,Guruswami2021}. We refer to~\cite{Haeupler2021,Con2023,Con2024,Liu2024} for surveys and further developments.

\subsection{Basic Definitions and Notation}
Let $q$ be a prime power, and let $\mathbb{F}_q$ be the finite field with $q$ elements. Let $\mathbb{F}_q^n$ be the set of all vectors of length $n$ over $\mathbb{F}_q$. For $\mathbf{x},\mathbf{y}\in\mathbb{F}_q^n$, the \emph{Hamming distance} $d_H(\mathbf{x},\mathbf{y})$ is the number of coordinates in which $\mathbf{x}$ and $\mathbf{y}$ differ. The \emph{Hamming weight} $\mathrm{wt}(\mathbf{x})$ of $\mathbf{x}$ is the number of its nonzero coordinates. The \emph{insdel distance} $d_I(\mathbf{x},\mathbf{y})$ is the minimum number of insertions and deletions required to transform $\mathbf{x}$ into $\mathbf{y}$. A common subsequence of $\mathbf{x}$ and $\mathbf{y}$ of length $l$ is given by indices $1\le i_1<\cdots<i_l\le n$ and $1\le j_1<\cdots<j_l\le n$ with $(x_{i_1},\ldots,x_{i_l})=(y_{j_1},\ldots,y_{j_l})$. Let $l_{\mathrm{LCS}}(\mathbf{x},\mathbf{y})$ be the length of a longest common subsequence of $\mathbf{x}$ and $\mathbf{y}$. Then~\cite[Lemma~1]{DoDuc2021}
\begin{equation}\label{equation015}
d_I(\mathbf{x},\mathbf{y})=2\bigl(n-l_{\mathrm{LCS}}(\mathbf{x},\mathbf{y})\bigr).
\end{equation}
In particular, $d_I(\mathbf{x},\mathbf{y})$ is even. The longest common subsequence problem has been widely studied in discrete mathematics~\cite{Adi2010}. For a code $\mathscr{C}\subseteq\mathbb{F}_q^n$ with $|\mathscr{C}|\ge2$, the \emph{minimum Hamming distance} and the \emph{minimum insdel distance} of $\mathscr{C}$ are
\[
d_H(\mathscr{C})=\min\{d_H(\mathbf{x},\mathbf{y}):\mathbf{x}\ne\mathbf{y}\in\mathscr{C}\}\quad\text{and}\quad d_I(\mathscr{C})=\min\{d_I(\mathbf{x},\mathbf{y}):\mathbf{x}\ne\mathbf{y}\in\mathscr{C}\},
\]
respectively. An ${[n,k]}_q$ code is a $k$-dimensional linear code in $\mathbb{F}_q^n$, and an $[n,k]$ code means an ${[n,k]}_2$ code. Every code satisfies the direct upper bound $d_I(\mathscr{C})\le2d_H(\mathscr{C})$~\cite{Chen2022b,Ji2023}. In the Hamming metric, every ${[n,k]}_q$ code satisfies the Singleton bound $d_H(\mathscr{C})\le n-k+1$, and codes attaining it are called maximum distance separable (MDS) codes.

We write a vector $\mathbf{x}\in\mathbb{F}_q^n$ as $\mathbf{x}=(x_1,\ldots,x_n)$. Let $\mathbf{0}_n$ and $\mathbf{1}_n$ be the all-zero and all-one vectors of length $n$, and let $[n]=\{1,2,\dots,n\}$. For $\mathbf{x}\in\mathbb{F}_q^n$ and $\mathbf{w}\in\mathbb{F}_q^m$, let $\mathbf{x}\|\mathbf{w}\in\mathbb{F}_q^{n+m}$ be their concatenation. For a code $\mathscr{C}\subseteq\mathbb{F}_q^n$, let $\mathscr{C}\|\mathbf{w}=\{\mathbf{c}\|\mathbf{w}:\mathbf{c}\in\mathscr{C}\}$. We regard an element of $\mathbb{F}_q$ as a vector of length one.

\subsection{Related Work}\label{subsection004}
For linear codes under the insdel metric, Cheng \emph{et al.}~\cite{Cheng2023a} systematically studied their existence and performance. Specifically, they established the \emph{half-Singleton bound}~\cite[Corollary~5.2]{Cheng2023a}. Its non-asymptotic form~\cite{Chen2022b} asserts that every ${[n,k]}_q$ code $\mathscr{C}$ with $n>k\ge1$ satisfies
\begin{equation}\label{equation001}
d_I(\mathscr{C})\le\max\{2(n-2k+2),2\}.
\end{equation}
Ji \emph{et al.}~\cite[Theorem~3.1]{Ji2023} proved the \emph{strict half-Singleton bound}, which asserts that if such a code $\mathscr{C}$ does not contain the all-one codeword $\mathbf{1}_n$, then
\begin{equation}\label{equation002}
d_I(\mathscr{C})\le\max\{2(n-2k+1),2\}.
\end{equation}
We say that a linear code \emph{attains} the half-Singleton bound~\eqref{equation001} or the strict half-Singleton bound~\eqref{equation002} if equality holds in the corresponding bound. Earlier, Abdel-Ghaffar \emph{et al.}~\cite[Lemma~3]{AbdelGhaffar2010} had shown that a linear code correcting one deletion has rate at most $1/2$. Over large fields, Con \emph{et al.}~\cite[Theorem~8]{Con2023} proved the existence of Reed--Solomon (RS) codes attaining the half-Singleton bound. Random RS codes over fields of linear size approach this bound~\cite{Con2025}. Linear insdel codes approaching the half-Singleton bound were further studied in~\cite{Cheng2023b,Gross2026}. Liu and Tjuawinata~\cite{Liu2021} constructed two-dimensional RS codes with asymptotically optimal insdel error-correcting capability. For two-dimensional RS codes, the field size required to attain the half-Singleton bound was determined up to a constant factor~\cite{Con2024}. Beelen \emph{et al.}~\cite{Beelen2026} studied full-length RS codes against insdel errors. Liu~\cite{Liu2024} constructed generalized RS codes attaining the strict half-Singleton bound for every $n\ge2k$ over large fields. Further upper bounds on the minimum insdel distances of linear codes were given in~\cite{Chen2022a,Liu2023,Xie2024}.

The constructions above require fields whose size grows with the code length. However, the situation over a fixed small field, especially $\mathbb{F}_2$, is quite different. Ji \emph{et al.}~\cite[Theorem~5.3]{Ji2023} showed that, for $k\ge2$, binary linear codes attaining the half-Singleton bound have length at most $2k+1$, and binary linear codes without the all-one codeword attaining the strict half-Singleton bound have length at most $2k+2$. The binary linear $[2k,k]$ code consisting of all vectors $\mathbf{c}$ with $c_i=c_{2k+1-i}$ for $1\le i\le k$ attains the half-Singleton bound~\cite{AbdelGhaffar2010,Ji2023}, and binary linear codes of length $2k+1$ without the all-one codeword attaining the strict half-Singleton bound were given in~\cite[Proposition~4.5]{Ji2023}. Qiu \emph{et al.}~\cite{Qiu2026} studied the minimum insdel distances of subcodes of binary first-order Reed--Muller codes and simplex codes. They obtained binary linear codes with large minimum insdel distances. However, except in rare cases, these codes cannot attain the (strict) half-Singleton bound.

\subsection{The Conjecture}
The main conjecture on MDS codes in~\cite[Section~7.4]{Huffman2003} asserts that an ${[n,k]}_q$ MDS code with $2\le k\le q$ satisfies $n\le q+1$ unless $q$ is even and $k\in\{3,q-1\}$. In the latter case, $n\le q+2$. As an analogue of this conjecture, determining the maximum length of linear codes attaining the half-Singleton bound is a challenging problem~\cite{Chen2022b,Xie2024}. Over large fields, such codes exist for many lengths. In contrast, their lengths are very limited over $\mathbb{F}_2$. If $n\le2k-1$, then the half-Singleton bound~\eqref{equation001} reduces to $d_I(\mathscr{C})\le2$. Hence, every linear $[n,k]$ code attains~\eqref{equation001}. Similarly, if $n\le2k$, then every linear $[n,k]$ code without the all-one codeword attains the strict half-Singleton bound~\eqref{equation002}. For binary codes and $k\ge2$, let $N(k)$ denote the largest $n\ge2k$ such that some binary linear $[n,k]$ code attains the half-Singleton bound~\eqref{equation001}. Similarly, let $N^*(k)$ denote the largest $n>2k$ such that some binary linear $[n,k]$ code without the all-one codeword attains the strict half-Singleton bound~\eqref{equation002}. The results recalled in Section~\ref{subsection004} give
\begin{equation}\label{equation013}
2k\le N(k)\le 2k+1,
\end{equation}
\begin{equation}\label{equation014}
2k+1\le N^*(k)\le 2k+2.
\end{equation}
Based on a large number of experiments, Ji \emph{et al.}\ proposed the following conjecture.

\begin{conjecture}{\cite[Conjecture~5.4]{Ji2023}}\label{conjecture001}
Let $\mathscr{C}$ be a binary linear $[n,k]$ code.
\begin{enumerate}[1)]
\item If $n>2k$, $\mathbf{1}_n\notin\mathscr{C}$ and $\mathscr{C}$ attains the strict half-Singleton bound~\eqref{equation002}, then $\mathscr{C}$ is a $[2k+1,k]$ code with $d_I(\mathscr{C})=4$.
\item If $n\ge 2k$ and $\mathscr{C}$ attains the half-Singleton bound~\eqref{equation001}, then $\mathscr{C}$ is a $[2k,k]$ code with $d_I(\mathscr{C})=4$.
\end{enumerate}
\end{conjecture}

Since binary linear codes of lengths $2k$ and $2k+1$ attaining the respective bounds exist, for $k\ge2$, \textbf{Conjecture}~\ref{conjecture001} is equivalent to $N(k)=2k$ and $N^*(k)=2k+1$.

\subsection{Our Results}
In this paper, we prove the following theorem.

\begin{theorem}\label{theorem001}
Let $k\ge 2$. Every binary linear $[2k+2,k]$ code $\mathscr{C}$ with $\mathbf{1}_{2k+2}\notin\mathscr{C}$ satisfies $d_I(\mathscr{C})\le 4$.
\end{theorem}

By~\eqref{equation013} and~\eqref{equation014}, it suffices to exclude $n=2k+2$ in part~1) and $n=2k+1$ in part~2) of \textbf{Conjecture}~\ref{conjecture001}. Moreover, appending a zero coordinate to a binary linear $[2k+1,k]$ code gives a binary linear $[2k+2,k]$ code without the all-one codeword and with the same minimum insdel distance. Hence, Theorem~\ref{theorem001} yields the following corollary, which is exactly \textbf{Conjecture}~\ref{conjecture001} for $k\ge2$.

\begin{corollary}\label{corollary001}
Let $\mathscr{C}$ be a binary linear $[n,k]$ code with $k\ge 2$.
\begin{enumerate}[1)]
\item If $n>2k$, $\mathbf{1}_n\notin\mathscr{C}$ and $\mathscr{C}$ attains the strict half-Singleton bound~\eqref{equation002}, then $\mathscr{C}$ is a $[2k+1,k]$ code with $d_I(\mathscr{C})=4$.
\item If $n\ge 2k$ and $\mathscr{C}$ attains the half-Singleton bound~\eqref{equation001}, then $\mathscr{C}$ is a $[2k,k]$ code with $d_I(\mathscr{C})=4$.
\end{enumerate}
\end{corollary}

In other words, $N(k)=2k$ and $N^*(k)=2k+1$ for every $k\ge2$. Thus, the maximum lengths of binary linear codes attaining the half-Singleton bound and the strict half-Singleton bound are completely determined. This improves the upper bounds $N(k)\le2k+1$ and $N^*(k)\le2k+2$ in~\cite[Theorem~5.3]{Ji2023} by one. Therefore, \textbf{Conjecture}~\ref{conjecture001} holds for every $k\ge2$.

Our result has the following consequences. First, to the best of our knowledge, this is the first exact determination of these maximum lengths over a fixed finite field. Second, by Corollary~\ref{corollary001}, a binary linear $[n,k]$ code with $k\ge2$ attaining the half-Singleton bound has $n\le2k$, and such a code without the all-one codeword attaining the strict half-Singleton bound has $n\le2k+1$. In both cases, its minimum insdel distance is at most $4$. A linear code with minimum insdel distance $d_I$ can correct up to $d_I/2-1$ insdel errors~\cite{Ji2023}. Hence, a binary linear $[n,k]$ code with $k\ge2$ that can correct two insdel errors cannot attain the (strict) half-Singleton bound, while~\cite[Theorem~5.3]{Ji2023} gives this only for codes that can correct three insdel errors.

The rest of this paper is organized as follows. Section~\ref{section002} proves Theorem~\ref{theorem001} and Corollary~\ref{corollary001}. Section~\ref{section005} concludes the paper. In Section~\ref{section005}, we show that the bound in Theorem~\ref{theorem001} is attained and that both parts of \textbf{Conjecture}~\ref{conjecture001} fail for $k=1$. We also give an example showing that Theorem~\ref{theorem001} does not hold over $\mathbb{F}_4$.

\section{Proofs of Theorem~\ref{theorem001} and Corollary~\ref{corollary001}}\label{section002}

We first outline the proof of Theorem~\ref{theorem001}. Since the minimum insdel distance of a binary code is even by~\eqref{equation015}, it suffices to show that no code satisfies the following hypothesis:
\begin{equation}\tag{$\ast$}\label{equation003}
\text{$k\ge2$, $n=2k+2$, and $\mathscr{C}$ is an $[n,k]$ code with $\mathbf{1}_n\notin \mathscr{C}$ and $d_I(\mathscr{C})\ge6$.}
\end{equation}
In Section~\ref{subsection001}, we compare a codeword with a shift of another codeword. This gives strong restrictions on the sums of consecutive columns of a generator matrix of $\mathscr{C}$. In Section~\ref{subsection002}, we use these restrictions to show that $\mathscr{C}$ contains $\mathbf{1}_{n-3}\|\mathbf{0}_3$ or $\mathbf{0}_3\|\mathbf{1}_{n-3}$, and that the corresponding three columns of the generator matrix are equal. In Section~\ref{subsection003}, we complete the proof. If $k=2$, then $\mathbf{1}_{n-3}\|\mathbf{0}_3=\mathbf{1}_3\|\mathbf{0}_3$, which contradicts Lemma~\ref{lemma010}-1). If $k\ge3$, we shorten $\mathscr{C}$ on these three coordinates and append a zero coordinate. The resulting code satisfies hypothesis~\eqref{equation003} with $k-1$ in place of $k$, and all its codewords end with $0$. This contradicts Lemma~\ref{lemma011}-2). Finally, we deduce Corollary~\ref{corollary001} from Theorem~\ref{theorem001}.

We need the following lemma.

\begin{lemma}\label{lemma005}
Let $\mathscr{C}\subseteq\mathbb{F}_2^n$ be a code with $|\mathscr{C}|\ge2$, and let $m\ge1$. Then $\mathbf{1}_{n+m}\notin\mathscr{C}\|\mathbf{0}_m$ and $d_I(\mathscr{C}\|\mathbf{0}_m)=d_I(\mathscr{C})$.
\end{lemma}
\begin{proof}
The first statement is clear. Let $\mathbf{x},\mathbf{y}\in\mathbb{F}_2^n$. Appending $\mathbf{0}_m$ to a common subsequence of $\mathbf{x}$ and $\mathbf{y}$ gives a common subsequence of $\mathbf{x}\|\mathbf{0}_m$ and $\mathbf{y}\|\mathbf{0}_m$. Conversely, deleting the last $m$ symbols of a common subsequence of $\mathbf{x}\|\mathbf{0}_m$ and $\mathbf{y}\|\mathbf{0}_m$ of length at least $m$ gives a common subsequence of $\mathbf{x}$ and $\mathbf{y}$. Hence, $l_{\mathrm{LCS}}(\mathbf{x}\|\mathbf{0}_m,\mathbf{y}\|\mathbf{0}_m)=l_{\mathrm{LCS}}(\mathbf{x},\mathbf{y})+m$. Therefore, $d_I(\mathscr{C}\|\mathbf{0}_m)=d_I(\mathscr{C})$ by~\eqref{equation015}.
\end{proof}

\subsection{Consecutive Columns of a Generator Matrix}\label{subsection001}
For $\mathbf{x},\mathbf{y}\in\mathbb{F}_2^n$ and $t\in[n]$, let $F_t(\mathbf{x},\mathbf{y})\in\mathbb{F}_2^{n-1}$ be the vector whose $j$-th coordinate is
\begin{equation}\label{equation004}
F_t(\mathbf{x},\mathbf{y})_j=\begin{cases}x_j+y_{j+1}, & 1\le j<t,\\ x_{j+1}+y_{j+1}, & t\le j\le n-1.\end{cases}
\end{equation}
By~\eqref{equation004}, $F_t(\mathbf{x},\mathbf{y})$ is the sum of the vector obtained from $\mathbf{x}$ by deleting $x_t$ and the vector obtained from $\mathbf{y}$ by deleting $y_1$. The coordinates in which these two vectors agree form a common subsequence of $\mathbf{x}$ and $\mathbf{y}$ of length $n-1-\mathrm{wt}(F_t(\mathbf{x},\mathbf{y}))$. Therefore,
\begin{equation}\label{equation005}
l_{\mathrm{LCS}}(\mathbf{x},\mathbf{y})\ge n-1-\mathrm{wt}(F_t(\mathbf{x},\mathbf{y})).
\end{equation}

For $j\in[n-1]$, let $\mathbf{e}_j\in\mathbb{F}_2^{n-1}$ be the vector of weight $1$ whose $j$-th coordinate is $1$. By~\eqref{equation004}, for every $t\in[n-1]$,
\begin{equation}\label{equation006}
F_t(\mathbf{x},\mathbf{y})+F_{t+1}(\mathbf{x},\mathbf{y})=(x_t+x_{t+1})\,\mathbf{e}_t.
\end{equation}

Assume that hypothesis~\eqref{equation003} holds. By~\eqref{equation015}, $l_{\mathrm{LCS}}(\mathbf{x},\mathbf{y})\le n-3$ for all distinct $\mathbf{x},\mathbf{y}\in \mathscr{C}$. By the direct upper bound $d_I(\mathscr{C})\le 2d_H(\mathscr{C})$, every nonzero codeword has weight at least $3$. We use the following notation.
\begin{itemize}
\item All vectors are row vectors, and $\mathbf{a}^{\top}$ denotes the transpose of a vector $\mathbf{a}$. $\mathbf{G}=(\mathbf{g}_1^{\top},\dots,\mathbf{g}_n^{\top})$ is a generator matrix of $\mathscr{C}$ with $\mathbf{g}_i\in\mathbb{F}_2^k$.
\item For $i\in[n-1]$, let
\[
\boldsymbol{\delta}_i=\mathbf{g}_i+\mathbf{g}_{i+1}\in\mathbb{F}_2^k\textit{ and } \mathbf{h}_i=\mathbf{g}_i\|\mathbf{g}_{i+1}\in\mathbb{F}_2^{2k}.
\]
For $\mathbf{u},\mathbf{v}\in\mathbb{F}_2^k$, $\mathbf{x}=\mathbf{u}\mathbf{G}$ and $\mathbf{y}=\mathbf{v}\mathbf{G}$, we have $\mathbf{u}\boldsymbol{\delta}_i^{\top}=x_i+x_{i+1}$ and $(\mathbf{u}\|\mathbf{v})\mathbf{h}_i^{\top}=x_i+y_{i+1}$. By the definition of $\boldsymbol{\delta}_i$, we have
\begin{equation}\label{equation007}
\mathbf{g}_{j+1}=\mathbf{g}_1+\boldsymbol{\delta}_1+\dots+\boldsymbol{\delta}_j\text{ for all } j\in[n-1].
\end{equation}
\item For vectors $\mathbf{a}_i$ over $\mathbb{F}_2$, $\mathrm{span}(\mathbf{a}_1,\dots,\mathbf{a}_m)$ and $\mathrm{span}(\mathbf{a}_i:\ i\in\mathcal{J})$ denote the subspaces spanned by the listed vectors, and $\mathrm{rank}(\mathbf{a}_1,\dots,\mathbf{a}_m)$ and $\mathrm{rank}(\mathbf{a}_i:\ i\in\mathcal{J})$ denote their dimensions.
\end{itemize}
Reversing the order of the coordinates preserves hypothesis~\eqref{equation003} and the length of a longest common subsequence. Consequently, every result in this section also holds with the roles of the first and the last coordinates interchanged.

The next lemma holds for arbitrary vectors $\mathbf{g}_1,\dots,\mathbf{g}_n\in\mathbb{F}_2^k$, and hypothesis~\eqref{equation003} is not needed.

\begin{lemma}\label{lemma006}
Let $1\le L<n$, and let $\mathcal{T}=\{i\in[L]:\ \boldsymbol{\delta}_i\notin\mathrm{span}(\boldsymbol{\delta}_l:\ l\in[L]\setminus\{i\})\}$. Then at most one nonzero $\mathbf{a}\in\mathbb{F}_2^L$ with $a_i=0$ for all $i\in[L]\setminus\mathcal{T}$ satisfies
\begin{equation}\label{equation008}
\sum_{i=1}^La_i\mathbf{g}_{i+1}=\mathbf{0}_k,
\end{equation}
and such a vector $\mathbf{a}$ satisfies $\sum_{i=1}^La_i=1$.
\end{lemma}
\begin{proof}
Let $\mathbf{a}\in\mathbb{F}_2^L$ be a nonzero vector with $a_i=0$ for all $i\in[L]\setminus\mathcal{T}$ that satisfies~\eqref{equation008}. Assume, for a contradiction, that $\sum_{i=1}^La_i=0$. Substituting~\eqref{equation007} into~\eqref{equation008}, we obtain
\[
\mathbf{0}_k=\Bigl(\sum_{i=1}^La_i\Bigr)\mathbf{g}_1+\sum_{i=1}^{L}c_i\boldsymbol{\delta}_i=\sum_{i=1}^{L}c_i\boldsymbol{\delta}_i,\text{ where } c_i=\sum_{l=i}^{L}a_l .
\]
Let $j$ be the largest index with $a_j=1$. Then $j\in\mathcal{T}$ and $c_j=a_j=1$. Hence, $\boldsymbol{\delta}_j\in\mathrm{span}(\boldsymbol{\delta}_l:\ l\in[L]\setminus\{j\})$, which contradicts $j\in\mathcal{T}$. Therefore, $\sum_{i=1}^La_i=1$.

Let $\mathbf{a}$ and $\mathbf{a}'$ be nonzero vectors in $\mathbb{F}_2^L$ that satisfy~\eqref{equation008} and $a_i=a'_i=0$ for all $i\in[L]\setminus\mathcal{T}$. Then $\mathbf{a}+\mathbf{a}'$ satisfies~\eqref{equation008}, $a_i+a'_i=0$ for all $i\in[L]\setminus\mathcal{T}$, and $\sum_{i=1}^L(a_i+a'_i)=1+1=0$. By the first part of this proof, $\mathbf{a}+\mathbf{a}'=\mathbf{0}_L$, i.e., $\mathbf{a}=\mathbf{a}'$.
\end{proof}

\begin{lemma}\label{lemma007}
Assume that hypothesis~\eqref{equation003} holds. Let $1\le L\le n-2$ and $L<t\le n$ with $\mathrm{rank}(\boldsymbol{\delta}_1,\dots,\boldsymbol{\delta}_L)=k$, and let $\mathcal{T}$ be as in Lemma~\ref{lemma006}. For $\mathbf{u},\mathbf{v}\in\mathbb{F}_2^k$ with $(\mathbf{u}\|\mathbf{v})\mathbf{h}_i^{\top}=0$ for all $i\in\mathcal{T}$, put $\mathbf{x}=\mathbf{u}\mathbf{G}$ and $\mathbf{y}=\mathbf{v}\mathbf{G}$. Then the following hold.
\begin{enumerate}[1)]
\item If $(\mathbf{u},\mathbf{v})\ne(\mathbf{0}_k,\mathbf{0}_k)$, then $\mathrm{wt}(F_t(\mathbf{x},\mathbf{y}))\ge2$.
\item $\mathrm{wt}(F_t(\mathbf{x},\mathbf{y}))$ is even.
\end{enumerate}
\end{lemma}
\begin{proof}
1) Assume, for a contradiction, that $\mathrm{wt}(F_t(\mathbf{x},\mathbf{y}))\le1$. Then~\eqref{equation005} gives $l_{\mathrm{LCS}}(\mathbf{x},\mathbf{y})\ge n-2$. As $l_{\mathrm{LCS}}(\mathbf{x},\mathbf{y})\le n-3$ for distinct codewords, we obtain $\mathbf{x}=\mathbf{y}$, and hence $\mathbf{u}=\mathbf{v}$. In particular, $\mathbf{u}\ne\mathbf{0}_k$, because $(\mathbf{u},\mathbf{v})\ne(\mathbf{0}_k,\mathbf{0}_k)$. For every $l\in[L]$, we have $l<t$, and~\eqref{equation004} gives
\[
F_t(\mathbf{x},\mathbf{y})_l=x_l+x_{l+1}=\mathbf{u}\boldsymbol{\delta}_l^{\top}.
\]
Since $\mathbf{u}\ne\mathbf{0}_k$ and $\boldsymbol{\delta}_1,\dots,\boldsymbol{\delta}_L$ span $\mathbb{F}_2^k$, at least one of $\mathbf{u}\boldsymbol{\delta}_1^{\top},\dots,\mathbf{u}\boldsymbol{\delta}_L^{\top}$ is $1$. Together with $\mathrm{wt}(F_t(\mathbf{x},\mathbf{y}))\le1$, this implies that there is exactly one $j\in[L]$ with $\mathbf{u}\boldsymbol{\delta}_j^{\top}=1$, and $\mathbf{u}\boldsymbol{\delta}_l^{\top}=0$ for all $l\in[L]\setminus\{j\}$. Since $\mathbf{u}\boldsymbol{\delta}_j^{\top}=1$ and $\mathbf{u}\boldsymbol{\delta}_l^{\top}=0$ for all $l\in[L]\setminus\{j\}$, the vector $\boldsymbol{\delta}_j$ is not a linear combination of $\boldsymbol{\delta}_l$ with $l\in[L]\setminus\{j\}$. Thus, $j\in\mathcal{T}$. However, since $\mathbf{u}=\mathbf{v}$, we have $\mathbf{u}\boldsymbol{\delta}_j^{\top}=(\mathbf{u}\|\mathbf{v})\mathbf{h}_j^{\top}=0$, a contradiction.

2) Let
\[
\mathcal{W}=\{\mathbf{z}\in\mathbb{F}_2^{n-1}:\ z_i=0\ \text{for all}\ i\in\mathcal{T}\},
\]
and let
\[
\mathcal{V}=\bigl\{F_t(\mathbf{u}'\mathbf{G},\mathbf{v}'\mathbf{G}):\ \mathbf{u}',\mathbf{v}'\in\mathbb{F}_2^k,\ (\mathbf{u}'\|\mathbf{v}')\mathbf{h}_i^{\top}=0\ \text{for all}\ i\in\mathcal{T}\bigr\}.
\]
Then $\dim\mathcal{W}=n-1-|\mathcal{T}|=2k+1-|\mathcal{T}|$. By linearity, $\mathcal{V}$ is a subspace of $\mathbb{F}_2^{n-1}$. Since $i\le L<t$ for every $i\in\mathcal{T}$,~\eqref{equation004} yields $F_t(\mathbf{u}'\mathbf{G},\mathbf{v}'\mathbf{G})_i=(\mathbf{u}'\|\mathbf{v}')\mathbf{h}_i^{\top}=0$ for all $i\in\mathcal{T}$. Hence, $\mathcal{V}\subseteq\mathcal{W}$.

The conditions on $(\mathbf{u}',\mathbf{v}')$ are $|\mathcal{T}|$ homogeneous linear equations in $2k$ variables, so their solution space has dimension at least $2k-|\mathcal{T}|$. Every nonzero solution $(\mathbf{u}',\mathbf{v}')$ satisfies the hypothesis of part~1), and hence $\mathrm{wt}(F_t(\mathbf{u}'\mathbf{G},\mathbf{v}'\mathbf{G}))\ge2$. Therefore, the linear map $(\mathbf{u}',\mathbf{v}')\mapsto F_t(\mathbf{u}'\mathbf{G},\mathbf{v}'\mathbf{G})$ is injective on this solution space, and $\mathcal{V}$ contains no vector of weight $1$. Consequently,
\begin{equation}\label{equation009}
\dim\mathcal{V}\ge2k-|\mathcal{T}|=\dim\mathcal{W}-1.
\end{equation}

Since $\mathcal{T}\subseteq[n-2]$ and $\mathcal{V}$ contains no vector of weight $1$, we have $\mathbf{e}_{n-1}\in\mathcal{W}\setminus\mathcal{V}$. Together with~\eqref{equation009}, this implies
\[
\dim\mathcal{V}=\dim\mathcal{W}-1=n-2-|\mathcal{T}|\quad\text{and}\quad\mathcal{W}=\mathcal{V}+\mathrm{span}(\mathbf{e}_{n-1}).
\]
Let $i\in[n-2]\setminus\mathcal{T}$. Since $\mathbf{e}_i\in\mathcal{V}+\mathrm{span}(\mathbf{e}_{n-1})$ and $\mathbf{e}_i\notin\mathcal{V}$, we have $\mathbf{e}_i+\mathbf{e}_{n-1}\in\mathcal{V}$. These $n-2-|\mathcal{T}|$ vectors are linearly independent, since $\mathbf{e}_i+\mathbf{e}_{n-1}$ is the only one of them whose $i$-th coordinate is $1$. Thus, they form a basis of $\mathcal{V}$. Each of them has weight $2$, and the sum of two binary vectors of even weight has even weight. Therefore, every vector in $\mathcal{V}$ has even weight. In particular, $F_t(\mathbf{x},\mathbf{y})\in\mathcal{V}$ has even weight.
\end{proof}

\begin{lemma}\label{lemma008}
Assume that hypothesis~\eqref{equation003} holds. Let $1\le L\le n-3$ with $\mathrm{rank}(\boldsymbol{\delta}_1,\dots,\boldsymbol{\delta}_L)=k$. Then the following hold.
\begin{enumerate}[1)]
\item $\mathrm{rank}(\boldsymbol{\delta}_{L+1},\dots,\boldsymbol{\delta}_{n-1})\le1$.
\item If $\mathbf{1}_L\|\mathbf{0}_{n-L}\in \mathscr{C}$, then $\boldsymbol{\delta}_{L+1}=\dots=\boldsymbol{\delta}_{n-1}=\mathbf{0}_k$.
\end{enumerate}
\end{lemma}
\begin{proof}
1) Fix $L<j<n$, and let $\mathcal{T}$ be as in Lemma~\ref{lemma006}. Denote by $\mathcal{U}^{\perp}$ the dual of $\mathcal{U}=\mathrm{span}(\mathbf{h}_i:\ i\in\mathcal{T})\subseteq\mathbb{F}_2^{2k}$. For every $\mathbf{u}\|\mathbf{v}\in\mathcal{U}^{\perp}$,~\eqref{equation006} with $t=j$ yields
\[
F_j(\mathbf{u}\mathbf{G},\mathbf{v}\mathbf{G})+F_{j+1}(\mathbf{u}\mathbf{G},\mathbf{v}\mathbf{G})=(\mathbf{u}\boldsymbol{\delta}_j^{\top})\mathbf{e}_j,
\]
where the left-hand side has even weight by Lemma~\ref{lemma007}-2). Hence, $(\mathbf{u}\|\mathbf{v})(\boldsymbol{\delta}_j\|\mathbf{0}_k)^{\top}=\mathbf{u}\boldsymbol{\delta}_j^{\top}=0$ for every $\mathbf{u}\|\mathbf{v}\in\mathcal{U}^{\perp}$, that is, $\boldsymbol{\delta}_j\|\mathbf{0}_k\in(\mathcal{U}^{\perp})^{\perp}=\mathcal{U}$. Consequently, $\boldsymbol{\delta}_j\|\mathbf{0}_k=\sum_{i=1}^La_i\mathbf{h}_i$ for some $\mathbf{a}\in\mathbb{F}_2^L$ with $a_i=0$ for all $i\in[L]\setminus\mathcal{T}$. Since $\mathbf{h}_i=\mathbf{g}_i\|\mathbf{g}_{i+1}$, comparing the first $k$ coordinates yields
\begin{equation}\label{equation010}
\boldsymbol{\delta}_j=\sum_{i=1}^La_i\mathbf{g}_i,
\end{equation}
and comparing the last $k$ coordinates yields~\eqref{equation008}.

The conditions on $\mathbf{a}$ in Lemma~\ref{lemma006} do not depend on $j$. Hence, by Lemma~\ref{lemma006}, there is a vector $\mathbf{a}'\in\mathbb{F}_2^L$ such that $\mathbf{a}\in\{\mathbf{0}_L,\mathbf{a}'\}$ for all $L<j<n$. By~\eqref{equation010}, we obtain $\boldsymbol{\delta}_j\in\{\mathbf{0}_k,\ \sum_{i=1}^La'_i\mathbf{g}_i\}$ for all $L<j<n$. Therefore, $\mathrm{rank}(\boldsymbol{\delta}_{L+1},\dots,\boldsymbol{\delta}_{n-1})\le1$.

2) Suppose that $\mathbf{1}_L\|\mathbf{0}_{n-L}=\mathbf{v}\mathbf{G}$ for some $\mathbf{v}\in\mathbb{F}_2^k$. Then $\mathbf{v}\mathbf{g}_i^{\top}=1$ for $i\in[L]$ and $\mathbf{v}\mathbf{g}_i^{\top}=0$ for $L<i\le n$. Let $L<j<n$, and let $\mathbf{a}$ be as in~\eqref{equation010}. Then it follows from~\eqref{equation010} that
\[
0=\mathbf{v}\mathbf{g}_j^{\top}+\mathbf{v}\mathbf{g}_{j+1}^{\top}=\mathbf{v}\boldsymbol{\delta}_j^{\top}=\sum_{i=1}^La_i\,\mathbf{v}\mathbf{g}_i^{\top}=\sum_{i=1}^La_i.
\] Since $\mathbf{a}$ satisfies~\eqref{equation008}, $a_i=0$ for all $i\in[L]\setminus\mathcal{T}$ and $\sum_{i=1}^La_i=0$, Lemma~\ref{lemma006} gives $\mathbf{a}=\mathbf{0}_L$. Therefore, $\boldsymbol{\delta}_j=\mathbf{0}_k$ by~\eqref{equation010}.
\end{proof}

\subsection{Some Special Codewords}\label{subsection002}

\begin{lemma}\label{lemma009}
Assume that hypothesis~\eqref{equation003} holds and that $\mathbf{g}_{n-2}=\mathbf{g}_{n-1}=\mathbf{g}_n\ne\mathbf{0}_k$. Let
\[
\mathscr{D}=\{(c_1,\dots,c_{n-3}):\ \mathbf{c}\in\mathscr{C},\ (c_{n-2},c_{n-1},c_n)=\mathbf{0}_3\}.
\]
Then $\mathscr{D}$ is a $[2k-1,k-1]$ code with $\mathscr{D}\|\mathbf{0}_3\subseteq\mathscr{C}$ and $d_I(\mathscr{D})\ge6$.
\end{lemma}
\begin{proof}
Since $\mathbf{g}_{n-2}=\mathbf{g}_{n-1}=\mathbf{g}_n$, we have
\[
\mathscr{D}\|\mathbf{0}_3=\{\mathbf{u}\mathbf{G}:\ \mathbf{u}\in\mathbb{F}_2^k,\ \mathbf{u}\mathbf{g}_n^{\top}=0\}.
\]
Since $\mathbf{g}_n\ne\mathbf{0}_k$, the rank--nullity theorem shows that $\mathscr{D}$ is a $[2k-1,k-1]$ code. Since $\mathscr{D}\|\mathbf{0}_3\subseteq\mathscr{C}$ and $\mathscr{D}\|\mathbf{0}_3$ has at least two codewords, Lemma~\ref{lemma005} yields $d_I(\mathscr{D})=d_I(\mathscr{D}\|\mathbf{0}_3)\ge d_I(\mathscr{C})\ge6$.
\end{proof}

\begin{lemma}\label{lemma010}
Assume that hypothesis~\eqref{equation003} holds. Then the following hold.
\begin{enumerate}[1)]
\item $\mathbf{0}_{n-3}\|\mathbf{1}_3\notin\mathscr{C}$ and $\mathbf{1}_3\|\mathbf{0}_{n-3}\notin\mathscr{C}$.
\item $\mathrm{rank}(\mathbf{g}_1,\dots,\mathbf{g}_{n-3})=k$.
\end{enumerate}
\end{lemma}
\begin{proof}
1) Assume, for a contradiction, that $\mathbf{0}_{n-3}\|\mathbf{1}_3\in \mathscr{C}$. Let $\mathbf{c}\in \mathscr{C}$ and $\mathbf{c}'=\mathbf{c}+(\mathbf{0}_{n-3}\|\mathbf{1}_3)\in\mathscr{C}$. Then $\mathbf{c}'\ne\mathbf{c}$ and
\[
c'_j=\begin{cases}c_j, & j\in[n-3],\\ c_j+1, & j\in\{n-2,n-1,n\}.\end{cases}
\]
If $c_i\ne c_{i'}$ for some $i,i'\in\{n-2,n-1,n\}$, then $c_i=c_{i'}+1=c'_{i'}$, and therefore
\[
(c_1,\dots,c_{n-3},c_i)=(c'_1,\dots,c'_{n-3},c'_{i'})
\]
is a common subsequence of $\mathbf{c}$ and $\mathbf{c}'$ of length $n-2$, which contradicts $l_{\mathrm{LCS}}(\mathbf{c},\mathbf{c}')\le n-3$. Hence, $c_{n-2}=c_{n-1}=c_n$. Since $\mathbf{c}\in\mathscr{C}$ is arbitrary and the $j$-th coordinate of $\mathbf{u}\mathbf{G}$ is $\mathbf{u}\mathbf{g}_j^{\top}$, we obtain $\mathbf{g}_{n-2}=\mathbf{g}_{n-1}=\mathbf{g}_n$. Note that $\mathbf{g}_n\ne\mathbf{0}_k$, since $\mathbf{0}_{n-3}\|\mathbf{1}_3\in\mathscr{C}$.

Let $\mathscr{D}$ be as in Lemma~\ref{lemma009}. By Lemma~\ref{lemma009}, $\mathscr{D}$ is a $[2k-1,k-1]$ code with $d_I(\mathscr{D})\ge6$. Since $\mathbf{1}_n\notin\mathscr{C}$ and $\mathbf{0}_{n-3}\|\mathbf{1}_3\in\mathscr{C}$, we have $\mathbf{1}_{n-3}\|\mathbf{0}_3=\mathbf{1}_n+(\mathbf{0}_{n-3}\|\mathbf{1}_3)\notin\mathscr{C}$, and therefore $\mathbf{1}_{n-3}\notin\mathscr{D}$. By the strict half-Singleton bound~\eqref{equation002}, applied with $k-1\ge1$, we obtain
\[
6\le d_I(\mathscr{D})\le 2\bigl((2k-1)-2(k-1)+1\bigr)=4,
\]
which is a contradiction. Applying the same argument to the first three coordinates instead of the last three, we obtain $\mathbf{1}_3\|\mathbf{0}_{n-3}\notin\mathscr{C}$.

2) Assume, for a contradiction, that $\mathrm{rank}(\mathbf{g}_1,\dots,\mathbf{g}_{n-3})<k$. Then there is a nonzero codeword $\mathbf{z}=\mathbf{0}_{n-3}\|\mathbf{w}$ with $\mathbf{w}\in\mathbb{F}_2^3$. Since $\mathrm{wt}(\mathbf{z})\ge3$, we obtain $\mathbf{w}=\mathbf{1}_3$, which contradicts part~1).
\end{proof}

\begin{lemma}\label{lemma011}
Assume that hypothesis~\eqref{equation003} holds. Then the following hold.
\begin{enumerate}[1)]
\item $\mathrm{rank}(\boldsymbol{\delta}_1,\dots,\boldsymbol{\delta}_{n-4})<k$.
\item There are $\mathbf{w},\mathbf{w}'\in\mathbb{F}_2^3$ with $\mathbf{1}_{n-3}\|\mathbf{w}\in\mathscr{C}$ and $\mathbf{w}'\|\mathbf{1}_{n-3}\in\mathscr{C}$.
\end{enumerate}
\end{lemma}
\begin{proof}
1) Assume, for a contradiction, that $\mathrm{rank}(\boldsymbol{\delta}_1,\dots,\boldsymbol{\delta}_{n-4})=k$. Let $L=n-4=2k-2$, and denote by $\mathcal{K}$ the dual of $\mathrm{span}(\mathbf{h}_1,\dots,\mathbf{h}_L)\subseteq\mathbb{F}_2^{2k}$. Then $\dim\mathcal{K}\ge2k-L=2$. For $\mathbf{u}\|\mathbf{v}\in\mathcal{K}$,~\eqref{equation004} yields $F_{n-3}(\mathbf{u}\mathbf{G},\mathbf{v}\mathbf{G})_i=(\mathbf{u}\|\mathbf{v})\mathbf{h}_i^{\top}=0$ for all $i\in[L]$, and hence
\[
F_{n-3}(\mathbf{u}\mathbf{G},\mathbf{v}\mathbf{G})=\mathbf{0}_L\|\psi(\mathbf{u}\|\mathbf{v}),\quad\text{where}\quad \psi(\mathbf{u}\|\mathbf{v})=(\mathbf{u}+\mathbf{v})\bigl(\mathbf{g}_{n-2}^{\top},\mathbf{g}_{n-1}^{\top},\mathbf{g}_n^{\top}\bigr)\in\mathbb{F}_2^3.
\]
Let $\mathcal{T}$ be as in Lemma~\ref{lemma006}. Since $\mathcal{T}\subseteq[L]$, Lemma~\ref{lemma007} applies to every $\mathbf{u}\|\mathbf{v}\in\mathcal{K}$ with $t=n-3$. By Lemma~\ref{lemma007}-1), $\psi(\mathbf{u}\|\mathbf{v})\ne\mathbf{0}_3$ for every nonzero $\mathbf{u}\|\mathbf{v}\in\mathcal{K}$. Hence, the linear map $\psi:\mathcal{K}\to\mathbb{F}_2^3$ is injective, and $|\psi(\mathcal{K})|=|\mathcal{K}|\ge4$. By Lemma~\ref{lemma007}-2), $\psi(\mathcal{K})$ consists of vectors of even weight. Since $\mathbb{F}_2^3$ has exactly four vectors of even weight, we obtain $\psi(\mathcal{K})=\{000,011,101,110\}$.

Choose $\mathbf{u}\|\mathbf{v},\mathbf{u}'\|\mathbf{v}'\in\mathcal{K}$ with $\psi(\mathbf{u}\|\mathbf{v})=(0,1,1)$ and $\psi(\mathbf{u}'\|\mathbf{v}')=(1,1,0)$. Since $\boldsymbol{\delta}_{n-2}=\mathbf{g}_{n-2}+\mathbf{g}_{n-1}$ and $\boldsymbol{\delta}_{n-1}=\mathbf{g}_{n-1}+\mathbf{g}_n$, we have
\[
(\mathbf{u}+\mathbf{v})\bigl(\boldsymbol{\delta}_{n-2}^{\top},\boldsymbol{\delta}_{n-1}^{\top}\bigr)=(1,0)\quad\text{and}\quad(\mathbf{u}'+\mathbf{v}')\bigl(\boldsymbol{\delta}_{n-2}^{\top},\boldsymbol{\delta}_{n-1}^{\top}\bigr)=(0,1).
\]
Suppose that $a\boldsymbol{\delta}_{n-2}+b\boldsymbol{\delta}_{n-1}=\mathbf{0}_k$ with $a,b\in\mathbb{F}_2$. Multiplying this equation on the left by $\mathbf{u}+\mathbf{v}$ and by $\mathbf{u}'+\mathbf{v}'$, we obtain $a=0$ and $b=0$, respectively. Thus, $\boldsymbol{\delta}_{n-2}$ and $\boldsymbol{\delta}_{n-1}$ are linearly independent. This contradicts Lemma~\ref{lemma008}-1) with $L=n-4$.

2) By part~1), there is a nonzero vector $\mathbf{u}\in\mathbb{F}_2^k$ with $\mathbf{u}\boldsymbol{\delta}_i^{\top}=0$ for $i\in[n-4]$. Then $\mathbf{x}=\mathbf{u}\mathbf{G}$ is a nonzero codeword. Since $x_i+x_{i+1}=\mathbf{u}\boldsymbol{\delta}_i^{\top}=0$ for $i\in[n-4]$, we have $x_1=\dots=x_{n-3}$. If $x_1=0$, then $\mathrm{wt}(\mathbf{x})\ge3$ gives $\mathbf{x}=\mathbf{0}_{n-3}\|\mathbf{1}_3$, which contradicts Lemma~\ref{lemma010}-1). Therefore, $x_i=1$ for $i\in[n-3]$, i.e., $\mathbf{x}=\mathbf{1}_{n-3}\|\mathbf{w}$ with $\mathbf{w}=(x_{n-2},x_{n-1},x_n)$. Applying the arguments of part~1) and of this paragraph to the first three coordinates instead of the last three, we obtain $\mathbf{w}'\in\mathbb{F}_2^3$ with $\mathbf{w}'\|\mathbf{1}_{n-3}\in\mathscr{C}$.
\end{proof}

\begin{lemma}\label{lemma012}
Assume that hypothesis~\eqref{equation003} holds. Then at least one of the following holds.
\begin{enumerate}[1)]
\item $\mathbf{1}_{n-3}\|\mathbf{0}_3\in \mathscr{C}$ and $\mathbf{g}_{n-2}=\mathbf{g}_{n-1}=\mathbf{g}_n$.
\item $\mathbf{0}_3\|\mathbf{1}_{n-3}\in \mathscr{C}$ and $\mathbf{g}_{1}=\mathbf{g}_{2}=\mathbf{g}_3$.
\end{enumerate}
\end{lemma}
\begin{proof}
By Lemma~\ref{lemma011}-2), there are $\mathbf{w},\mathbf{w}'\in\mathbb{F}_2^3$ such that $\mathbf{x}=\mathbf{1}_{n-3}\|\mathbf{w}$ and $\mathbf{y}=\mathbf{w}'\|\mathbf{1}_{n-3}$ are codewords of $\mathscr{C}$. Since $n-3\ge3$, the only vector of the form $\mathbf{1}_{n-3}\|\mathbf{w}=\mathbf{w}'\|\mathbf{1}_{n-3}$ is $\mathbf{1}_n$. Since $\mathbf{1}_n\notin\mathscr{C}$, we obtain $\mathbf{x}\ne\mathbf{y}$. If $\mathrm{wt}(\mathbf{x})\ge n-2$ and $\mathrm{wt}(\mathbf{y})\ge n-2$, then $\mathbf{1}_{n-2}$ is a common subsequence of $\mathbf{x}$ and $\mathbf{y}$, which contradicts $l_{\mathrm{LCS}}(\mathbf{x},\mathbf{y})\le n-3$. Since $\mathrm{wt}(\mathbf{x})\ge n-3$ and $\mathrm{wt}(\mathbf{y})\ge n-3$, we obtain $\mathrm{wt}(\mathbf{x})=n-3$ or $\mathrm{wt}(\mathbf{y})=n-3$. Hence, $\mathbf{x}=\mathbf{1}_{n-3}\|\mathbf{0}_3$ or $\mathbf{y}=\mathbf{0}_3\|\mathbf{1}_{n-3}$.

Suppose that $\mathbf{1}_{n-3}\|\mathbf{0}_3=\mathbf{v}\mathbf{G}\in \mathscr{C}$ for some $\mathbf{v}\in\mathbb{F}_2^k$. According to Lemma~\ref{lemma010}-2), the vectors $\mathbf{g}_1,\dots,\mathbf{g}_{n-3}$ span $\mathbb{F}_2^k$. By~\eqref{equation007}, we have $\mathbf{g}_1,\dots,\mathbf{g}_{n-3}\in\mathrm{span}(\mathbf{g}_1,\boldsymbol{\delta}_1,\dots,\boldsymbol{\delta}_{n-4})$. Consequently, $\mathrm{rank}(\boldsymbol{\delta}_1,\dots,\boldsymbol{\delta}_{n-4})\ge k-1$. Since $\mathbf{v}\boldsymbol{\delta}_i^{\top}$ is the sum of the $i$-th and $(i+1)$-th coordinates of $\mathbf{v}\mathbf{G}=\mathbf{1}_{n-3}\|\mathbf{0}_3$, we have $\mathbf{v}\boldsymbol{\delta}_i^{\top}=0$ for $i\in[n-4]$ and $\mathbf{v}\boldsymbol{\delta}_{n-3}^{\top}=1$. Thus, $\boldsymbol{\delta}_{n-3}\notin\mathrm{span}(\boldsymbol{\delta}_1,\dots,\boldsymbol{\delta}_{n-4})$. Since $\mathrm{rank}(\boldsymbol{\delta}_1,\dots,\boldsymbol{\delta}_{n-4})\ge k-1$, we obtain $\mathrm{rank}(\boldsymbol{\delta}_1,\dots,\boldsymbol{\delta}_{n-3})=k$. Lemma~\ref{lemma008}-2) with $L=n-3$ yields $\boldsymbol{\delta}_{n-2}=\boldsymbol{\delta}_{n-1}=\mathbf{0}_k$, i.e., $\mathbf{g}_{n-2}=\mathbf{g}_{n-1}=\mathbf{g}_n$. Hence, part~1) holds.

Similarly, suppose that $\mathbf{0}_3\|\mathbf{1}_{n-3}\in \mathscr{C}$. Applying the argument of the previous paragraph to the first three columns, we obtain $\mathbf{g}_1=\mathbf{g}_2=\mathbf{g}_3$. Thus, part~2) holds.
\end{proof}

\subsection{Completion of the Proofs}\label{subsection003}
\begin{proof}[Proof of Theorem~\ref{theorem001}]
As $d_I(\mathscr{C})$ is even by~\eqref{equation015}, it suffices to show that hypothesis~\eqref{equation003} does not hold. Assume, for a contradiction, that hypothesis~\eqref{equation003} holds. By Lemma~\ref{lemma012} and the symmetry noted in Section~\ref{subsection001}, we may assume that Lemma~\ref{lemma012}-1) holds, i.e.,
\begin{equation}\label{equation011}
\mathbf{1}_{n-3}\|\mathbf{0}_3\in \mathscr{C}\quad\text{and}\quad\mathbf{g}_{n-2}=\mathbf{g}_{n-1}=\mathbf{g}_n.
\end{equation}
According to Lemma~\ref{lemma011}-2), there is $\mathbf{w}\in\mathbb{F}_2^3$ with $\mathbf{w}\|\mathbf{1}_{n-3}\in\mathscr{C}$. Since $n-3\ge3$, the last coordinate of this codeword is $1$, and hence $\mathbf{g}_n\ne\mathbf{0}_k$. Let
\[
\mathscr{D}=\{(c_1,\dots,c_{n-3}):\ \mathbf{c}\in\mathscr{C},\ (c_{n-2},c_{n-1},c_n)=\mathbf{0}_3\}.
\]
By~\eqref{equation011} and Lemma~\ref{lemma009}, $\mathscr{D}$ is a $[2k-1,k-1]$ code with
\begin{equation}\label{equation012}
d_I(\mathscr{D})\ge6.
\end{equation}

Let $k\ge3$. By Lemma~\ref{lemma005} and~\eqref{equation012}, $\mathscr{D}\|0$ is a $[2(k-1)+2,\,k-1]$ code with
\[
k-1\ge2,\quad \mathbf{1}_{2k}\notin\mathscr{D}\|0\text{ and } d_I(\mathscr{D}\|0)=d_I(\mathscr{D})\ge6.
\]
Therefore, $\mathscr{D}\|0$ satisfies hypothesis~\eqref{equation003} with $k-1$ in place of $k$. From Lemma~\ref{lemma011}-2), there is $\mathbf{w}'\in\mathbb{F}_2^3$ with
\[
\mathbf{w}'\|\mathbf{1}_{2k-3}\in\mathscr{D}\|0.
\]
This is impossible, since $2k-3\ge1$ and the last coordinate of every codeword of $\mathscr{D}\|0$ is $0$.

Let $k=2$. Then $n=6$, and~\eqref{equation011} yields $\mathbf{1}_3\|\mathbf{0}_3\in\mathscr{C}$, which contradicts Lemma~\ref{lemma010}-1).

This leads to a contradiction in both cases. Hence, hypothesis~\eqref{equation003} does not hold, and therefore $d_I(\mathscr{C})\le4$. This completes the proof.
\end{proof}

\begin{proof}[Proof of Corollary~\ref{corollary001}]
1) Since $n>2k$, the definition of $N^*(k)$ and~\eqref{equation014} give $2k+1\le n\le2k+2$. Since $n-2k+1\ge2$, we have $d_I(\mathscr{C})=2(n-2k+1)$. If $n=2k+2$, then $d_I(\mathscr{C})=6$, which contradicts Theorem~\ref{theorem001}. Therefore, $n=2k+1$ and $d_I(\mathscr{C})=4$.

2) Since $n\ge2k$, the definition of $N(k)$ and~\eqref{equation013} give $2k\le n\le2k+1$. Since $n-2k+2\ge2$, we have $d_I(\mathscr{C})=2(n-2k+2)$. If $n=2k+1$, then $d_I(\mathscr{C})=6$. By Lemma~\ref{lemma005}, $\mathscr{C}\|0$ is a binary linear $[2k+2,k]$ code with $\mathbf{1}_{2k+2}\notin\mathscr{C}\|0$ and $d_I(\mathscr{C}\|0)=6$. This contradicts Theorem~\ref{theorem001}. Therefore, $n=2k$ and $d_I(\mathscr{C})=4$.
\end{proof}

\section{Conclusion and Remarks}\label{section005}
In this paper, we proved that $N(k)=2k$ and $N^*(k)=2k+1$ for every $k\ge2$. Therefore, \textbf{Conjecture}~\ref{conjecture001} holds for every $k\ge2$. We conclude with some remarks and a problem for further research.

The following remark shows that the bound in Theorem~\ref{theorem001} is attained.
\begin{remark}\label{remark001}
Let $\mathscr{P}_k=\{\mathbf{c}\in\mathbb{F}_2^{2k}: c_i=c_{2k+1-i}\ \text{for}\ i\in[k]\}$. By~\cite[Corollary~3.3]{Ji2023}, $\mathscr{P}_k$ has minimum insdel distance $4$. By Lemma~\ref{lemma005}, $\mathscr{P}_k\|\mathbf{0}_2$ is a binary linear $[2k+2,k]$ code without the all-one codeword and with minimum insdel distance $4$. Thus, the bound of Theorem~\ref{theorem001} is attained. Every codeword of $\mathscr{P}_k$ is a palindrome, so $\mathscr{P}_k$ is a reversible code. Reversible codes have applications to DNA codes~\cite{Kaur2020}.
\end{remark}

The hypothesis $k\ge2$ in Corollary~\ref{corollary001} cannot be dropped.
\begin{remark}\label{remark002}
Let $k=1$ and $n\ge4$. The code $\{\mathbf{0}_n,\,0\|\mathbf{1}_{n-1}\}$ does not contain $\mathbf{1}_n$ and has minimum insdel distance $2(n-1)=2(n-2k+1)$. Hence, it attains the strict half-Singleton bound~\eqref{equation002}, but it is not a $[2k+1,k]$ code. The code $\{\mathbf{0}_n,\mathbf{1}_n\}$, given in~\cite[Section~III]{Ji2023}, has minimum insdel distance $2n=2(n-2k+2)$. Thus, it attains the half-Singleton bound~\eqref{equation001}, but it is not a $[2k,k]$ code. Therefore, both parts of \textbf{Conjecture}~\ref{conjecture001} fail for $k=1$.
\end{remark}

Note that the binary hypothesis in Theorem~\ref{theorem001} is essential, as the following example shows.
\begin{example}\label{example001}
Let $\mathbb{F}_4=\{0,1,\omega,\omega^2\}$, where $\omega^2+\omega+1=0$, and let $\mathscr{C}$ be the ${[6,2]}_4$ code with generator matrix
\[
\mathbf{G}=\begin{pmatrix}1&0&0&1&\omega&1\\ 0&1&1&1&1&1\end{pmatrix}.
\]
A computation in Magma~\cite{Bosma1997} shows that $\mathbf{1}_6\notin\mathscr{C}$ and that $d_I(\mathscr{C})=6$.
\end{example}

Similarly to $N(k)$ and $N^*(k)$, let $N_q(k)$ and $N_q^*(k)$ denote the corresponding largest lengths of linear codes over $\mathbb{F}_q$ whenever they exist. It would be interesting to determine $N_q(k)$ and $N_q^*(k)$ for $q\ge3$. By Example~\ref{example001}, we have $N_4^*(2)\ge6>N^*(2)=5$, so the situation over $\mathbb{F}_4$ already differs from the binary case.

\bigskip
\noindent\textbf{Conflict of Interest:} The authors have no conflicts of interest to declare that are relevant to the content of this article.

\medskip
\noindent\textbf{Data Deposition Information:} Data sharing is not applicable to this article as no datasets were generated or analysed.

\medskip
\begin{sloppypar}
\noindent\textbf{Acknowledgement:} This work was supported by the National Natural Science Foundation of China under Grant 12671649, Nanyang Technological University under Research Grant 04INS000047C230GRT01, and the China Scholarship Council under Grant 202606690023. The authors used Claude Opus 5.5 to polish the English language of this manuscript.
\end{sloppypar}

\end{document}